\documentclass[fleqn,usenatbib]{mnras}

\usepackage{graphicx}
\usepackage{ifthen}
\usepackage{url}
\usepackage{amsmath}
\usepackage{bm}
\usepackage{lscape}
\usepackage{rotating}
\usepackage[graphicx]{realboxes}
\usepackage{supertabular}
\usepackage{pdfpages}
\usepackage{footnote}
\usepackage{hyperref}
\usepackage{amssymb}
\makesavenoteenv{tabular}
\makesavenoteenv{table}
\usepackage{enumitem}
\usepackage[T1]{fontenc}
\usepackage{tipa}
\usepackage{accents}

\usepackage{tablefootnote}
\usepackage{caption}

\hypersetup{
  colorlinks   = true,    
  urlcolor     = blue,    
  linkcolor    = blue,    
  citecolor    = blue      
}

\usepackage{enumitem}
\setlist[itemize]{leftmargin=*} 
\setlist[enumerate]{leftmargin=*} 

\usepackage{ulem}

\def\ltsima{$\; \buildrel < \over \sim \;$}
\def\lta{\lower.5ex\hbox{\ltsima}}
\def\gtsima{$\; \buildrel > \over \sim \;$}
\def\simgt{\lower.5ex\hbox{\gtsima}}
\usepackage{amsmath}

\def\s{\ifmmode \widetilde \else \~\fi}
\def\={\overline}

\def\spose#1{\hbox to 0pt{#1\hss}}

\def\lta{\mathrel{\spose{\lower 3pt\hbox{$\mathchar"218$}}
     \raise 2.0pt\hbox{$\mathchar"13C$}}}
\def\gta{\mathrel{\spose{\lower 3pt\hbox{$\mathchar"218$}}
     \raise 2.0pt\hbox{$\mathchar"13E$}}}
\def\Dt{\spose{\raise 1.5ex\hbox{\hskip3pt$\mathchar"201$}}}    
\def\dt{\spose{\raise 1.0ex\hbox{\hskip2pt$\mathchar"201$}}}    

\def\dotsfill{\leaders\hbox to 1em{\hss.\hss}\hfill}

\def\FeH{{\rm[Fe/H]}}

\defcitealias{Sestito26b}{MECHA--I}

\loadboldmathitalic 
\title[MECHA II]{ModElling the Chemo-dynamics in Hydrodynamical cosmological Analogues (MECHA) II: The accretion history of simulated satellite galaxies} 
\author[F. Sestito \& C. Kobayashi]{Federico Sestito$^{1}$\thanks{Email: \url{f.sestito@herts.ac.uk}} \& Chiaki Kobayashi$^{1}$
\\
$^{1}$ Centre for Astrophysics Research, Department of Physics, Astronomy and Mathematics, University of Hertfordshire, Hatfield AL10 9AB, UK
}
\pubyear{2026}
\date{Accepted XXX. Received YYY; in original form ZZZ}

\begin{document}
\maketitle 
\label{firstpage}
\pagerange{\pageref{firstpage}--\pageref{lastpage}}

\begin{abstract} 
We investigate the hierarchical accretion history of satellite galaxies spanning five orders of magnitude in stellar mass using our high-resolution chemo-dynamical cosmological zoom-in simulations of the Local Group. Using particle infall and birth times to distinguish between in-situ and accreted (ex-situ) stellar components, we characterise the diverse assembly pathways of these systems down to $\sim 10^4\,\mathrm{M_{\odot}}$. The ex-situ mass fraction varies significantly, ranging from $\sim 10^{-5}$ to $0.6$ of the total stellar mass, with more massive galaxies generally hosting a larger number of accreted systems.
While the timescale of in-situ star formation tends to be longer for more massive galaxies, the accretion time shows no significant mass dependence.
Spatially, accreted stars predominantly populate the extreme outskirts of low-mass galaxies ($\mathrm{ \lesssim 10^7\,M_{\odot}}$), while inner regions remain dominated by in-situ component.
Kinematically, accreted stars are systematically hotter than their in-situ counterparts, especially in low-mass galaxies ($\mathrm{ \lesssim 10^7\,M_{\odot}}$). 
Chemically, the accreted component is generally more metal-poor for systems with $\mathrm{ \gtrsim 10^6\,M_{\odot}}$, and we find that the small scatter in the overall mass--metallicity relation of satellite galaxies is caused by the variation in their accretion histories.
The elemental abundance dispersion is higher in the overall accreted component, particularly in minor mergers, regardless of the host mass. 
Our predictions can be used to identify accreted stars, as shown with the currently available data for Ursa Minor and Sextans.
\end{abstract}


\section{Introduction}
The standard model of cosmology, $\Lambda$ cold dark matter ($\Lambda$CDM), predicts that galaxies grow through the hierarchical clustering  of smaller systems \citep[e.g.][]{White78,Frenk88,NavarroFrenkWhite97}. 
Debris of accreted systems are detected as stellar streams or coherent dynamical clumps, when they merge into massive galaxies \citep[e.g.][]{Malin80,Helmi99,Majewski03}. In small galaxies, accretion events can form tidal tails and extended stellar haloes that may eventually dissolve into a featureless profile \citep[e.g.][]{Johnston96,Helmi03,Deason22}. In some cases, accreted stars can also be detected through peculiar chemical imprints, as they originated in a system that has underwent a different chemical evolution from the central galaxy \citep[][and references therein]{Helmi20}. 

Finding past accretion events remains challenging at the dwarf-galaxy scale, as these systems are faint and relatively small, and high-resolution spectroscopic data remain scarce.
Recently, Gaia-based algorithms enabled us to efficiently exclude foreground Milky Way contamination and to identify new candidate member stars in the extreme outskirts of Local Group dwarf galaxies \citep[e.g.][]{Battaglia22,Longeard22,Pace22,Qi22,Jensen24}, some of which are confirmed by spectroscopy \citep[e.g.][]{Chiti18,Filion21,Longeard22,Longeard23,Roederer23,Waller23,Sestito23scl,Sestito23Umi,Sestito26}.

Spectroscopic observations also provide chemical abundances of stars in dwarf galaxies, and the mean metallicities of Local Group dwarf galaxies broadly follow the mass--metallicity relation \citep[e.g.][]{Kirby13}.
Some systems show sub-populations of stars with multi-peaked metallicity distributions and distinct line-of-sight velocity distributions \citep[e.g.][]{Cicuendez18,Pace20,Chiti21,Roederer23,Sestito23scl,Sestito23Umi,Sestito24Sgr2,Tolstoy23,Tolstoy25}. However, metallicities and velocities alone are not sufficient to determine the origin of multiple stellar populations in dwarf galaxies \citep[e.g.][]{Genina19,BenitezLlambay16,Revaz18}.
Detailed elemental abundances are crucial for assessing whether signatures of past accretion events are present in dwarf galaxies.
Although such measurements are limited, some dwarf galaxies host stars with chemical patterns that are peculiar relative to the bulk of the system \citep[e.g.][]{Venn12,Chiti21,Roederer23,Sestito23Umi}, hinting that accretion events also occurred on dwarf-galaxy scales.

Multi-object spectroscopic (MOS) surveys will provide a major leap in our understanding of the accretion history of these galaxies. 
On-going and future surveys that are already providing radial velocities, metallicities, and elemental abundances to study these chemo-dynamical processes include PFS \citep{PFS,PFSGA}, 4MOST \citep{4MOST_hrdisk,4MOST_dwarf}, DESI \citep[][]{DESI16,DESIstellarcat,Sestito26}, and WEAVE \citep{WEAVE12,WEAVE24}.
Theoretical models that can interpret the observations data to constrain the accretion events are required.

In \citet{Sestito26b}, the first paper of this series (hereafter \citetalias{Sestito26b}), we introduced our high- and medium- resolution chemo-dynamical cosmological zoom-in simulations of a Local Group analogue, and showed that we can reproduce the observed physical quantities of Local Group satellites (mass--metallicity relation, velocity dispersion, star formation duration time etc.).
Our simulation follows inhomogeneous enrichment of all stable elements using the latest nucleosynthesis yields \citep{Kobayashi20}.
This allowed us to predict that satellite galaxies have a narrower elemental abundance dispersion than the Milky Way-like main body.

In this paper, we use the high-resolution simulation (1) to characterise the hierarchical accretion history (e.g. their number and the ex-situ mass fraction) of each satellite galaxy across $\sim$5 orders of magnitude in stellar mass, and (2) to test whether accreted stars have chemical and dynamical properties that differ from the in-situ component of the same galaxy. Section~\ref{Sec:sims} describes our cosmological simulations, and Section~\ref{Sec:algo} describes the algorithm used to identify accreted stars in each simulated galaxy. The number of accreted systems and the evolution of mass as a function of time are discussed in Section~\ref{Sec:growth}. Section~\ref{Sec:position} shows that the accreted components are mostly located in the outskirts of galaxies and are generally kinematically hotter than the in-situ ones. The  metallicity distributions and elemental abundances of the accreted stars w.r.t. the in-situ stars are discussed in Section~\ref{Sec:metalabu}. In Section~\ref{Sec:example}, we apply our findings to discuss how some stars in the Ursa Minor and Sextans dwarf galaxies might be of accreted origin. A summary is provided in Section~\ref{Sec:summary}.

\section{Methods}\label{Sec:sims}
\begin{figure*}
\includegraphics[width=1\textwidth]{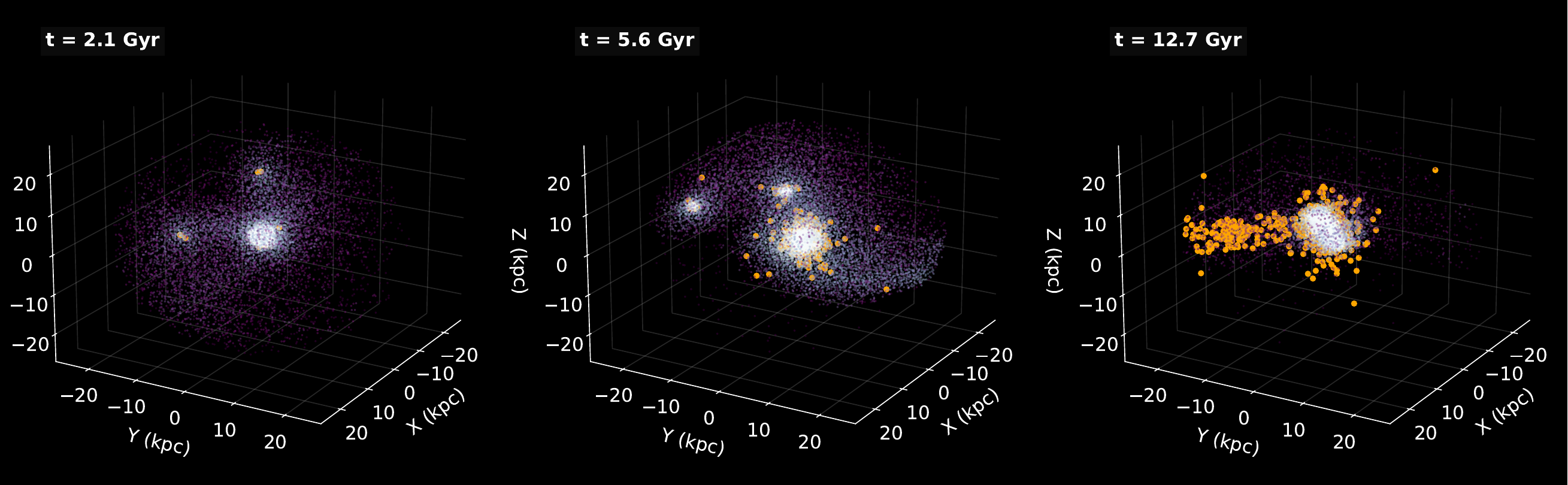}
\caption{Hierarchical accretion history of Aq-C-4-sub105. The member star particles are plotted with orange markers, and the gas particle number density is overplotted with a grey colour map. Each panel represents three different snapshots at 2.1, 5.6, and 12.7 Gyr after the Big Bang, centred on the oldest star of the galaxy.}
\label{Fig:example}
\end{figure*} 

\subsection{Our Simulation}
The simulations are run\footnote{The simulations were run on the DiRAC High Performance Computing Facility and on the Linux Cluster at the University of Hertfordshire (UK).} using our chemo-dynamical simulation code originally developed in \citet{Kobayashi07}, based on \textsc{Gadget-3} \citep[see][for \textsc{Gadget-2}]{Springel05}. The code includes relevant baryonic physics, such as metallicity-dependent radiative cooling, star formation, stellar thermal feedback, and chemical enrichment of all stable elements from carbon to uranium. It contains the latest set of nucleosynthesis yields that well reproduces the elemental abundances of stars in the solar neighbourhood \citep{Kobayashi20,Kobayashi20b}.
More details on star formation and enrichment are described in \citet{Sestito26b}. Briefly, our thermal and chemical feedback includes core-collapse supernovae (Type II supernovae, hypernovae \citealt{Kobayashi06}, and failed supernovae; \citealt{Kobayashi20}) with the metallicity-dependent hypernova fraction \citep{Kobayashi11b}; Type Ia supernovae \citep{Kobayashi20b} with the progenitor model in \citet{Kobayashi09}; asymptotic giant branch stars, electron-capture supernovae, and neutron star mergers as in \citealt{Kobayashi20}; and stellar winds from stars of all mass ranges with the chemical composition at birth.

The initial condition is the Aq-C halo taken from \citet{Scannapieco12} with the mass resolution of gas particles $\sim 5 \times 10^4 \rm{M_{\odot}}$ (see Table~1 in \citealt{Sestito26b}), and the physical processes that shaped the central Milky Way-type galaxy was analysed in detail in \citet{Vincenzo20}.
Its satellite galaxies were identified in \citetalias{Sestito26b}. In this paper, we trace the stellar particles back over cosmic time to investigate hierarchical accretion across a range of stellar masses.

An example of a hierarchical accretion history is shown in the three panels of Figure~\ref{Fig:example}. Star particles of the galaxy Aq-C-4-sub105 are denoted by orange dots, while the number density of the gas particles is shown with a blue-to-gray colour map. Each panel shows the 3D Cartesian positions at a given cosmic time $t$, centred on the main progenitor.
Two accreting systems can be found in both the left and central panels ($t = 2.1$~Gyr and $t = 5.6$~Gyr, respectively), while one disrupted galaxy in the right panel ($t = 12.7$~Gyr).
The accreting galaxies deposit star, gas, and dark matter particles into the main progenitor. The gas particles in the first two panels form bridges between the galaxies; in the right panel, the gas has settled in the main progenitor.
In total, Aq-C-4-sub105 experienced five accretion events. In the following, we discuss how galaxies grow and whether or not the chemo-dynamical properties of accreted stars differ from those of stars formed in-situ.

\subsection{Tracing stellar particles and accreted systems}\label{Sec:algo}

\begin{figure}
\includegraphics[width=0.5\textwidth]{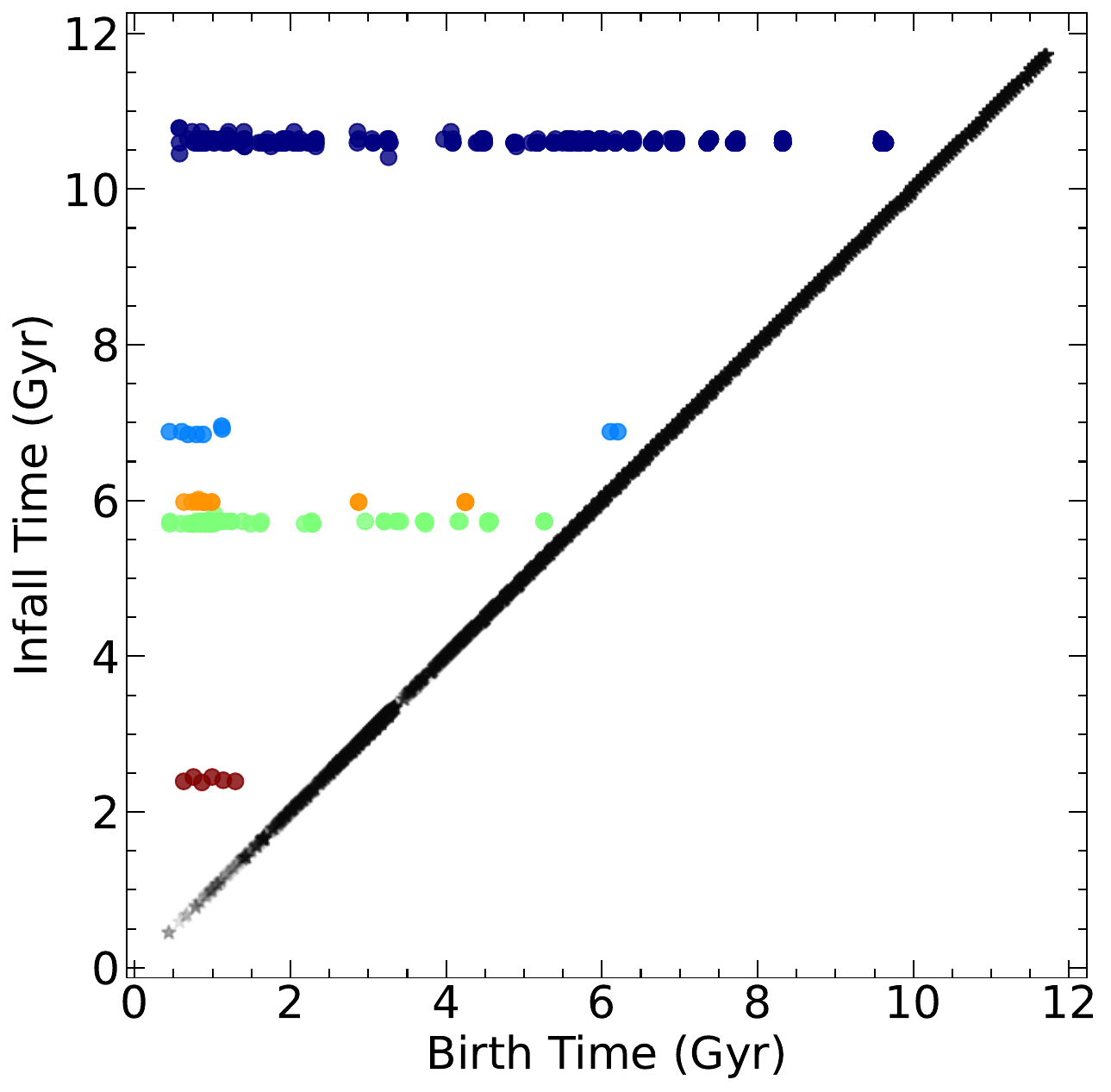}\\
\includegraphics[width=0.5\textwidth]{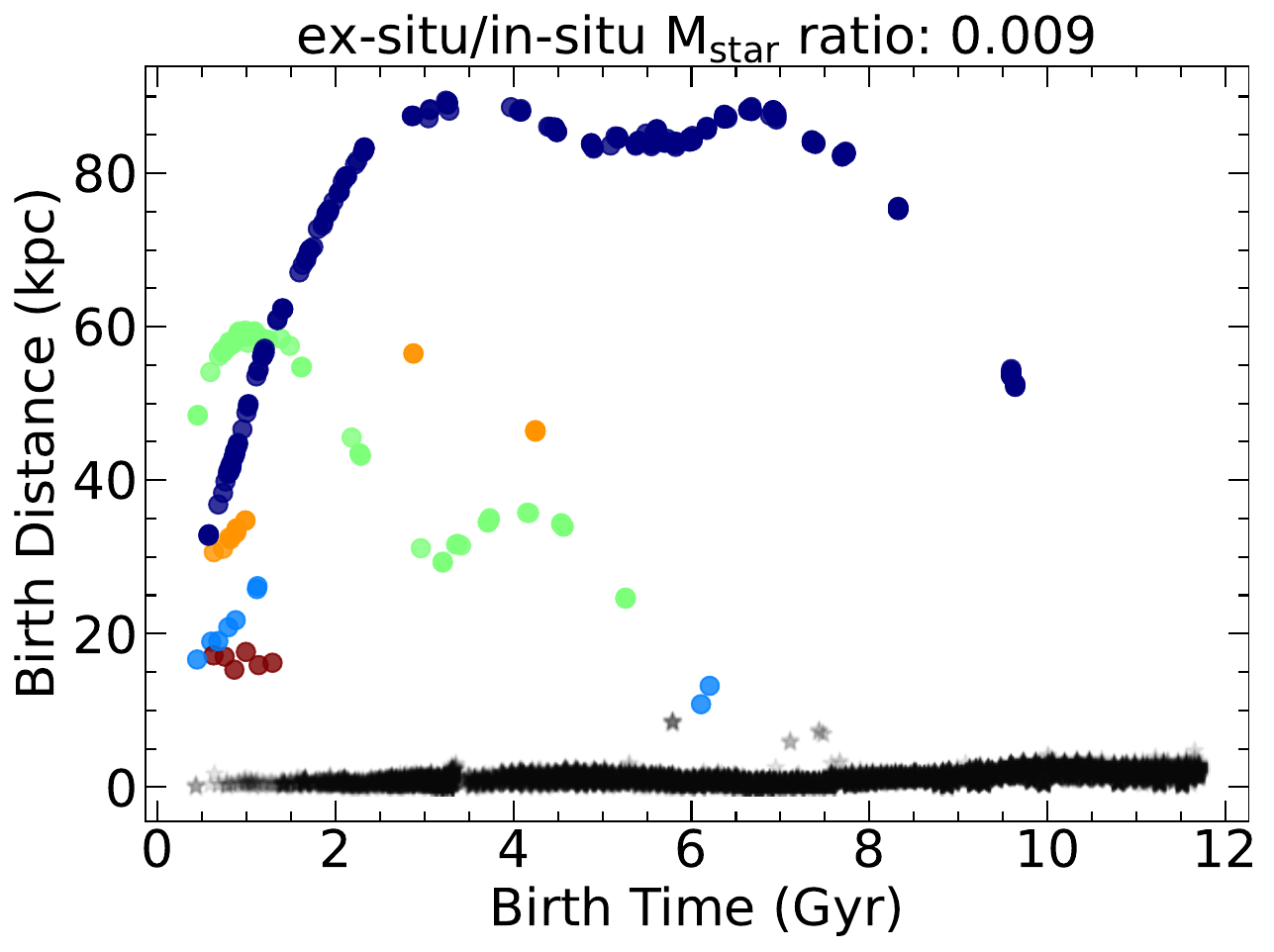}
\caption{Infall time, birth time, and birth distance for star particles in Aq-C-4-sub105. \textbf{Top panel:} Infall time vs. birth time. \textbf{Bottom panel:} Birth distance vs. birth time. Ex-situ stars are denoted by coloured circles. Each accreted system, detected by the DBSCAN algorithm, is represented by a different colour. In-situ stars show a line of black star markers.}
\label{Fig:infall}
\end{figure}

In our zoom-in simulations of Milky Way-type galaxies, 223 satellite galaxies are identified \citep{Sestito26b} with an algorithm based on the  \textsc{HDBSCAN} python package\footnote{\url{https://github.com/scikit-learn-contrib/hdbscan}} \citep{McInnes2017}. In this work, we use those systems with stellar masses in the range $7\times10^4 \lesssim \rm{M_{\star} (M_{\odot})} \lesssim 5\times10^9$.

For each simulated galaxy, we identify the oldest star particle and its birth snapshot. The position of the oldest star particle is then set as the origin of the Cartesian coordinate system in each subsequent snapshot. We store the birth snapshots of younger star particles and their birth positions. We also identify the infall snapshot, defined as the time when the particle enters within a certain distance from the oldest star, say 10~kpc. Finally, the birth and infall snapshots are converted into cosmic times. For each system, in-situ stars are defined as those for which the infall time is identical to the birth time, whereas ex-situ (i.e. accreted) stars have infall times larger than their birth times. By construction, the infall time cannot be smaller than the birth time. We then use an algorithm based on the \textsc{HDBSCAN} Python package to identify clusters in the infall time distribution, since an accreted system deposits its member stars at very similar infall times. Our method to identify accreted and in-situ stars is similar to that adopted in other works, which is also based on the birth positions \citep[e.g.][and references therein]{Tissera13,Celiz25,GonzalezJara25}. The smallest cluster identified with this algorithm is set to have at least 5 star particles.

Figure~\ref{Fig:infall} shows how our method work wells for splitting in-situ and ex-situ components in an example galaxy.
The top panel shows the infall time versus the birth time for stars in the simulated satellite galaxy Aq-C-4-sub105. Ex-situ stars, identified with the \textsc{DBSCAN} algorithm, are marked with coloured circles (one colour per system), while in-situ particles are denoted by black star markers. The bottom panel of Figure~\ref{Fig:infall} displays the birth distance as a function of birth time, with the same colour coding as in the top panel. In the case of Aq-C-4-sub105, the stellar-mass ratio between the ex-situ and in-situ components is $0.009$.

We then repeat this procedure for all galaxies in our simulation, with the exception of the central Milky Way-like galaxy, which will be described in Sestito et al. (in prep.). This allows us to study the number of accretion events and the ex-to-in-situ stellar-mass ratio as a function of total stellar mass of galaxies in a Milky-Way mass halo.

\subsection{Defining the main progenitors}
The ex-situ classification assumes that the oldest star particle is of in-situ origin. However, this may be incorrect if the oldest particle formed in a small building block which accreted a larger system later. 
In this case, the ex-to-in-situ mass-ratio can be larger than 1, and such a high mass ratio ($>1$) is found for only 6 out of 208 galaxies.
We inspected the infall time, birth time, birth distance, and birth time distributions for these six galaxies to determine which building block should be considered as the main progenitor.

Among these six galaxies, three systems had several accretion events (7, 7, and 12, respectively), each triggering the formation of new stars. In these cases, the formation site of the oldest particle is adopted as the main progenitor.
Two other systems are among the least massive galaxies, and all of their building blocks are composed of fewer than 10 particles and have very similar system masses.  
Hence, we keep the formation site of the oldest particle as the main progenitor.
The remaining system, Aq-C-4-sub27, had only one accretion event, which is much more massive than the formation site of the oldest particle. In this case, we reverse the scenario and consider the oldest particle and its formation site as accreted.



\section{Growth of galaxy mass}\label{Sec:growth}
\begin{figure}
\includegraphics[width=0.5\textwidth]{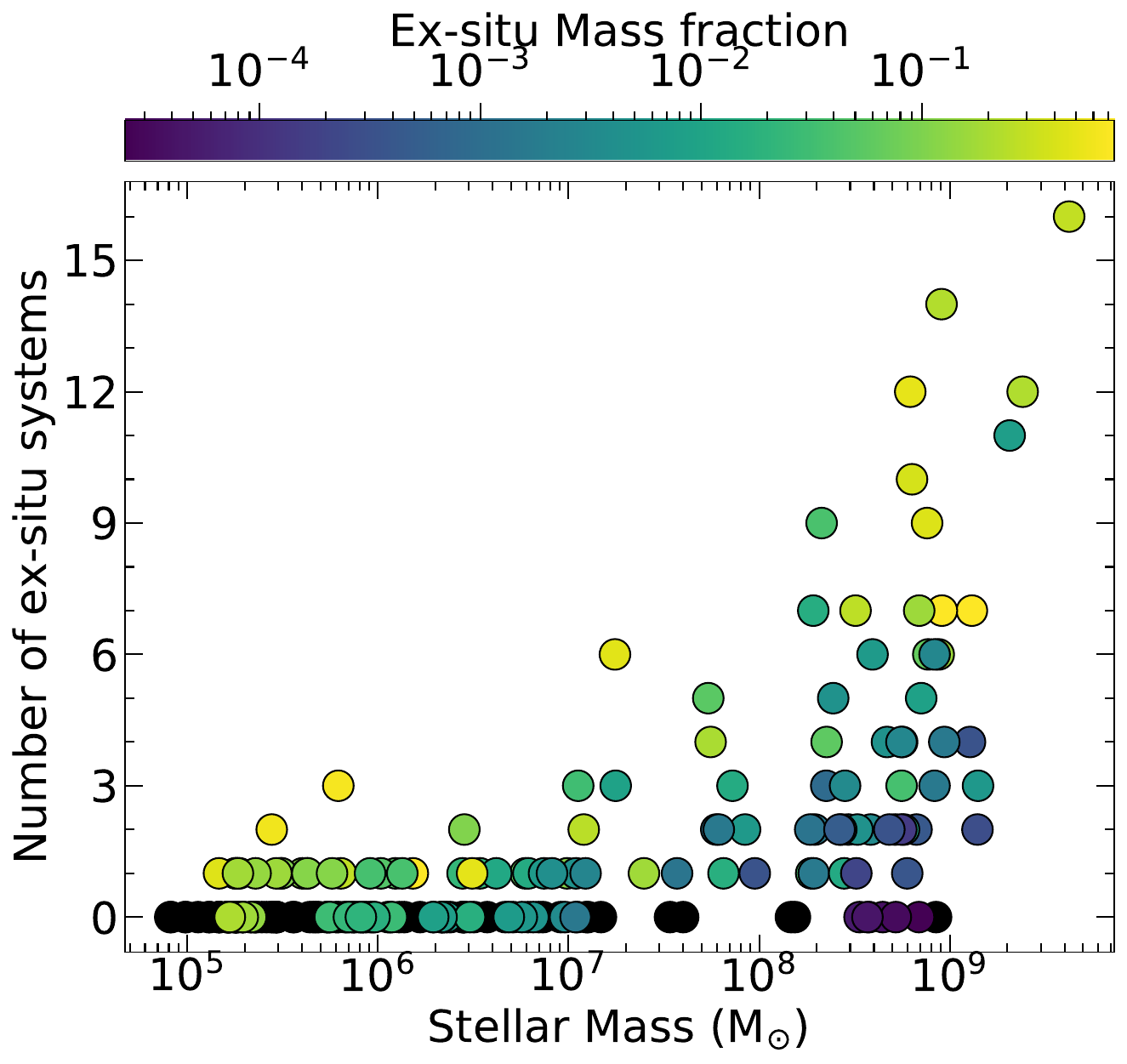}
\caption{Number of ex-situ systems vs stellar mass, colour-coded by the ex-situ  mass fraction to the total stellar mass. Black markers at the bottom line denote the galaxies with neither accreted systems nor accreted stars identified.}
\label{Fig:number_ratio}
\end{figure}

\begin{figure*}
\includegraphics[width=1\textwidth]{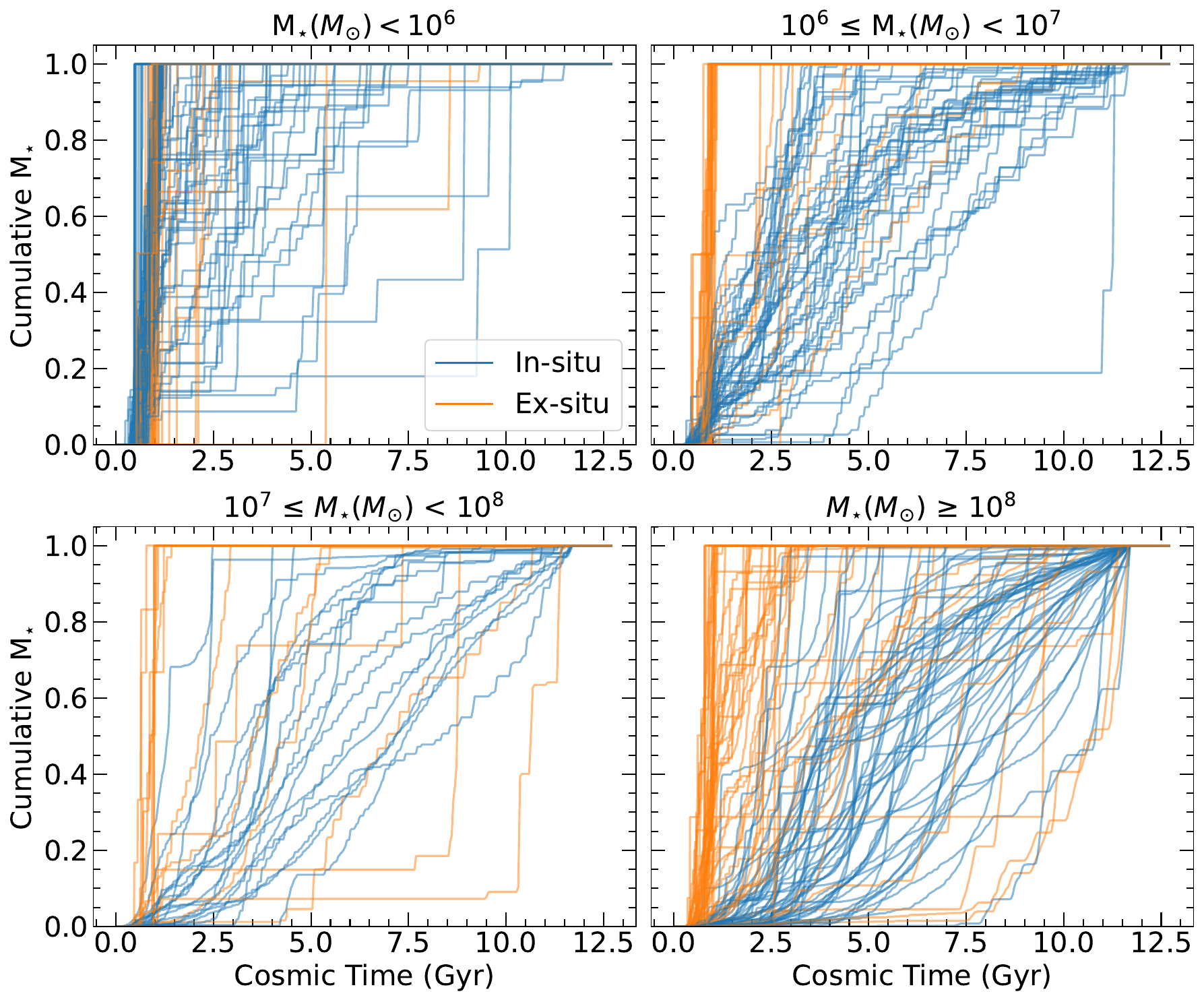}
\caption{Cumulative stellar mass as a function of Cosmic time of all simulated galaxies. Blue and orange lines denote the in-situ and the ex-situ components, respectively.  Each panel represents a different stellar mass range, which is reported in the panel's title.}
\label{Fig:growth}
\end{figure*}

The number of accreted, ex-situ systems for each galaxy is shown in Figure~\ref{Fig:number_ratio} as a function of stellar mass. Each marker is colour-coded by the ex-situ mass fraction, defined as the ratio between the accreted stellar mass and the total stellar mass of the system (i.e. in-situ plus ex-situ stars) at present-day mass. The figure shows that the galaxies with larger stellar mass can have a higher number of accreted systems. In addition, at fixed stellar mass, the ex-situ mass fraction increases with the number of accreted systems. Some galaxies have no identified accretion events, but some of these still contain accreted stars (coloured points with zero ex-situ system at the bottom of the figure). This can be explained by the fact that our algorithm did not find a cluster but the ex-situ stars accreted individually. Systems with neither accreted stars nor identified accreted systems are marked with black circles.

Recently, \citet{Deason23} studied the mass spectrum of accreted galaxies using metallicity-distribution-function modelling, focusing on Local Group dwarf galaxies with stellar masses $\rm{M_{\star} \lesssim 2\times10^7\,M_{\odot}}$, and discussed the possible accreted mass as a function of galaxy magnitude. For example, for a system like Fornax, \citet{Deason23} estimated between 1 and 4 accreted galaxies with magnitude $M_V\sim 8$, which roughly corresponds to an accreted stellar mass of $\rm{M_{\star} \sim 10^5\,M_{\odot}}$. They also predicted from their metallicity-distribution-function modelling, applied to observations, that Fornax might have experienced a higher number of accretion events composed of much smaller and fainter systems. For comparison, our simulated systems with stellar masses around that of Fornax experienced between 0 and 6 accretion events (in Figure~\ref{Fig:number_ratio}). Our accreted mass fraction is generally $\sim 10^{-2}$, resulting in an accreted mass of $\rm{M_{\star} \sim 10^5\,M_{\odot}}$, compatible with the results of \citet{Deason23}. Similarly, \citet{Celiz25} used the TNG50 cosmological hydrodynamical simulations \citep[e.g.][]{Pillepich19,Nelson19} to study the formation of stellar haloes around galaxies. They found that only a few percent of the stars are of accreted origin in galaxies with $\rm{M_{\star} \sim 10^8\,M_{\odot}}$, which is consistent with our findings, although the initial conditions are very different.

\begin{figure}
\includegraphics[width=0.5\textwidth]{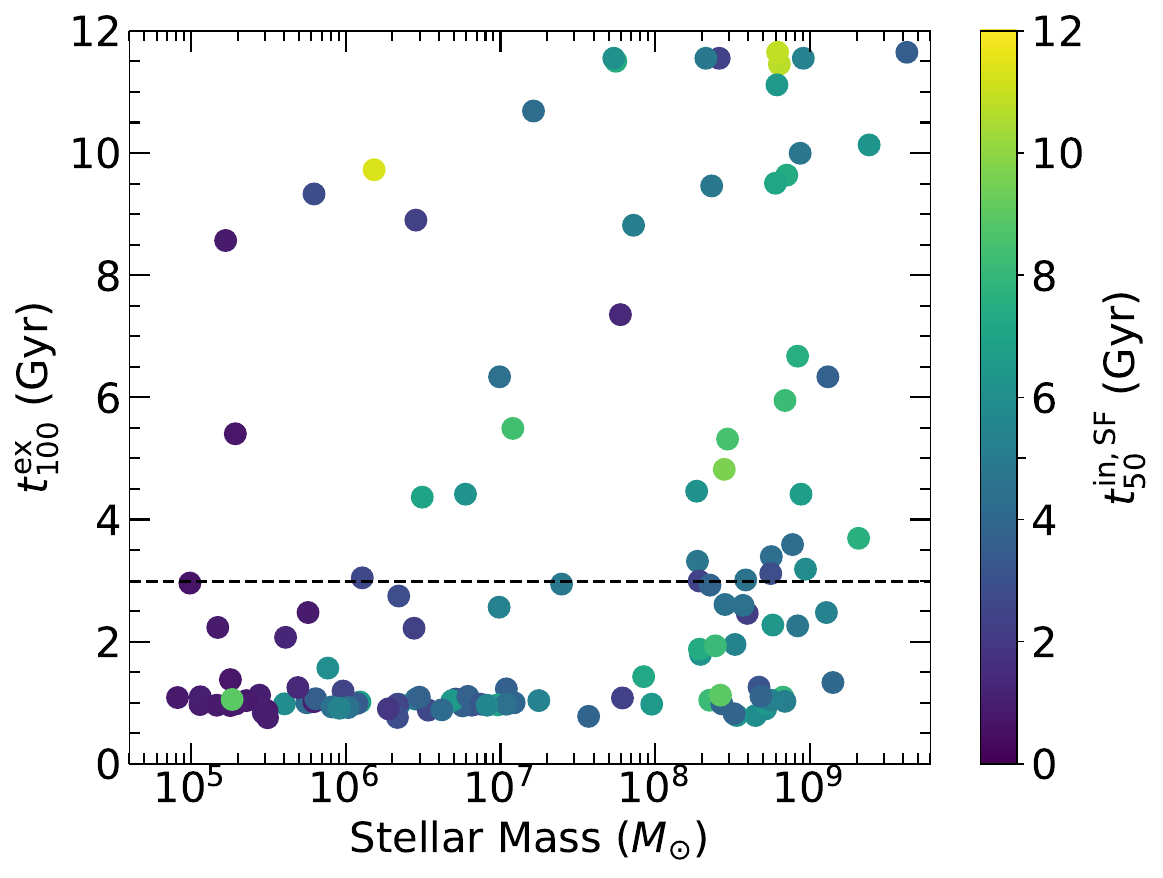}
\caption{The last accretion epoch vs systemic stellar mass. The dashed line indicates the time at which two third of our galaxies have completed their accretion events. Markers are colour-coded by the time at which each galaxy reach 50 percent of the in-situ star formation.
}
\label{Fig:time}
\end{figure}

The four panels of Figure~\ref{Fig:growth} display the cumulative stellar-mass fraction of the in-situ (blue lines) and ex-situ (orange lines) components, respectively, of all simulated galaxies as a function of cosmic time. Each panel shows galaxies in a given stellar-mass bin, from the least massive (top left, $<10^6M_\odot$) to the most massive systems (bottom right, $\ge10^8M_\odot$).
In the least massive systems, the majority of in-situ stars form early on. As the stellar mass increases, the duration of star formation is prolonged and occurs in multiple episodes, which  are likely triggered by accretion events.
For the accreted component, a variety of accretion histories can be seen. Some galaxies experience only a few accretion events, especially at the lowest-mass end, whereas others undergo a more chaotic assembly phase with multiple subsequent accretion events.

Figure~\ref{Fig:time} shows the cosmic time of the last accretion of systems, i.e. $t^{ex}_{100}$, for each galaxy as a function of total stellar mass. 
As shown in Figure~\ref{Fig:time}, accretion events mostly occur and end at the earliest epochs, but the last accretion epoch spans in a wide range. For two thirds of the systems in our sample, the accretion events end at a cosmic time of $2.98$~Gyr, which is shown with the dashed line in the figure.  Our findings are similar to those discussed by \citet{Deason22}, who adopt either warm or cold dark-matter cosmologies: the majority of accretion events occur at the earliest epochs, especially the most massive ones.  

Markers in Figure~\ref{Fig:time} are colour-coded by the time at which the in-situ star formation reach 50 percent, i.e. $t^{\rm in, SF}_{50}$; these are similar to $t^{\rm SF}_{50}$ shown in \citet{Sestito26b}, but measured for in-situ stars only in each galaxy.
The majority of galaxies with a late last accretion epoch also display large $t^{\rm in, SF}_{50}$, which means that the late wet merger events have triggered the new in-situ star formation.

\section{Positions and kinematics}\label{Sec:position}

\begin{figure}
\includegraphics[width=0.5\textwidth]{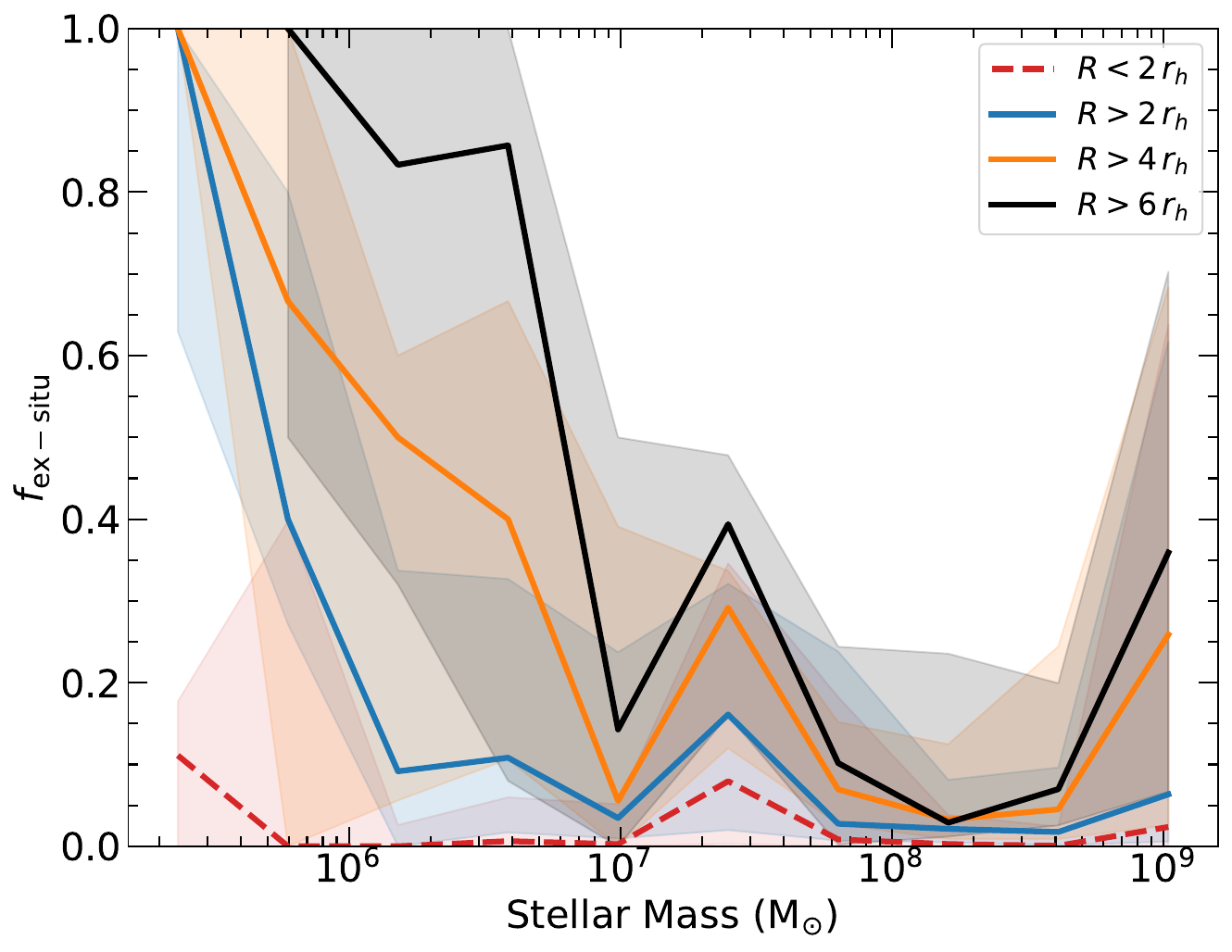}
\caption{Radial dependence of the  fraction of ex-situ stars against systemic stellar mass. The fraction is calculated as the ratio between the number of accreted star particles and the total number of star particles (beyond or within the same radius). Shaded areas correspond to the 68th-percentile around the median values shown by the solid (outer regions) and dashed lines (inner region).}
\label{Fig:distance}
\end{figure}

As galaxies grow through accretion events, it is natural to ask whether there are differences in the positions and velocities of the accreted and in-situ components. The results presented in this section can therefore help interpret observational data. In observed galaxies, the (projected) positions of stars can be obtained from photometry, while the line-of-sight velocity can be derived even from low-resolution spectroscopy.

\subsection{The outskirts dominated by accreted stars}
For each galaxy, we derive the fraction of accreted, ex-situ stars, $\rm{f_{ex-situ}}$, defined as the ratio between the number of accreted stars and the total number of stars, within or beyond a given radius: for the inner region ($R<2r_{\rm h}$) and for the outskirts at $R>2,4,6r_{\rm h}$. The values of $\rm{f_{ex-situ}}$ are reported in Figure~\ref{Fig:distance} as a function of systemic stellar mass, where $r_{\rm h}$ denotes the half-light radius (see \S~2.1 of \citetalias{Sestito26b}).
The running medians of the fractions are shown with dashed lines (inner regions), solid lines (outskirts), and their 68th percentiles with shaded areas.

Independently of stellar mass, the inner regions are strongly dominated by in-situ stars, i.e. $\rm{f_{ex-situ}}\ll 0.1$. The outskirts, on the other hand, show a different trend where in general, the fraction of ex-situ stars increases with radius.
In galaxies with $\rm{M_{\star} \lesssim 10^7\,M_{\odot}}$ at $R>6r_h$, the ex-situ fraction can be $\rm{f_{ex-situ}}>0.8$ and the majority of stars are of accreted origin.
Adopting a smaller distance threshold, accreted stars can make up $\sim$50\% of the stars in galaxies with $\rm{M_{\star} \lesssim 2\times 10^6\,M_{\odot}}$ ($R>4r_h$) and with $\rm{M_{\star} \lesssim 6\times 10^5\,M_{\odot}}$ ($R>2r_h$).
In more massive galaxies with $\rm{M_{\star} \gtrsim 10^7\,M_{\odot}}$, the fraction of accreted stars is usually below $\rm{f_{ex-situ}}<0.4$. Overall, we find that accreted stars are preferentially located in the outskirts of galaxies.

Our findings are in line with previous results based on cosmological hydrodynamical simulations. For instance, \citet{Celiz25} analysed massive galaxies ($\rm{10^8\lesssim M_{\star}(M_{\odot})\lesssim 10^{11}}$) from the TNG50 simulations and found that the accreted component is predominant ($>50$~percent) at radii $\gtrsim 15$~kpc, corresponding to $\gtrsim 7r_{\rm h}$. This is outside the ranges in half-light radii and stellar mass considered in our zoom-in simulation; nonetheless, we also find a clear increase in the accreted fraction at the highest masses and for the most external radial cut (black line in the figure), reaching 40\%. Similarly, \citet{BenitezLlambay16}, using the CLUES simulations \citep{Gottloeber10}, found that mergers increase the size of the stellar halo around galaxies, implying that it is built through hierarchical accretion and is therefore mostly populated by ex-situ stars.

\subsection{Accreted stars being kinematically hot}

\begin{figure}
\includegraphics[width=0.5\textwidth]{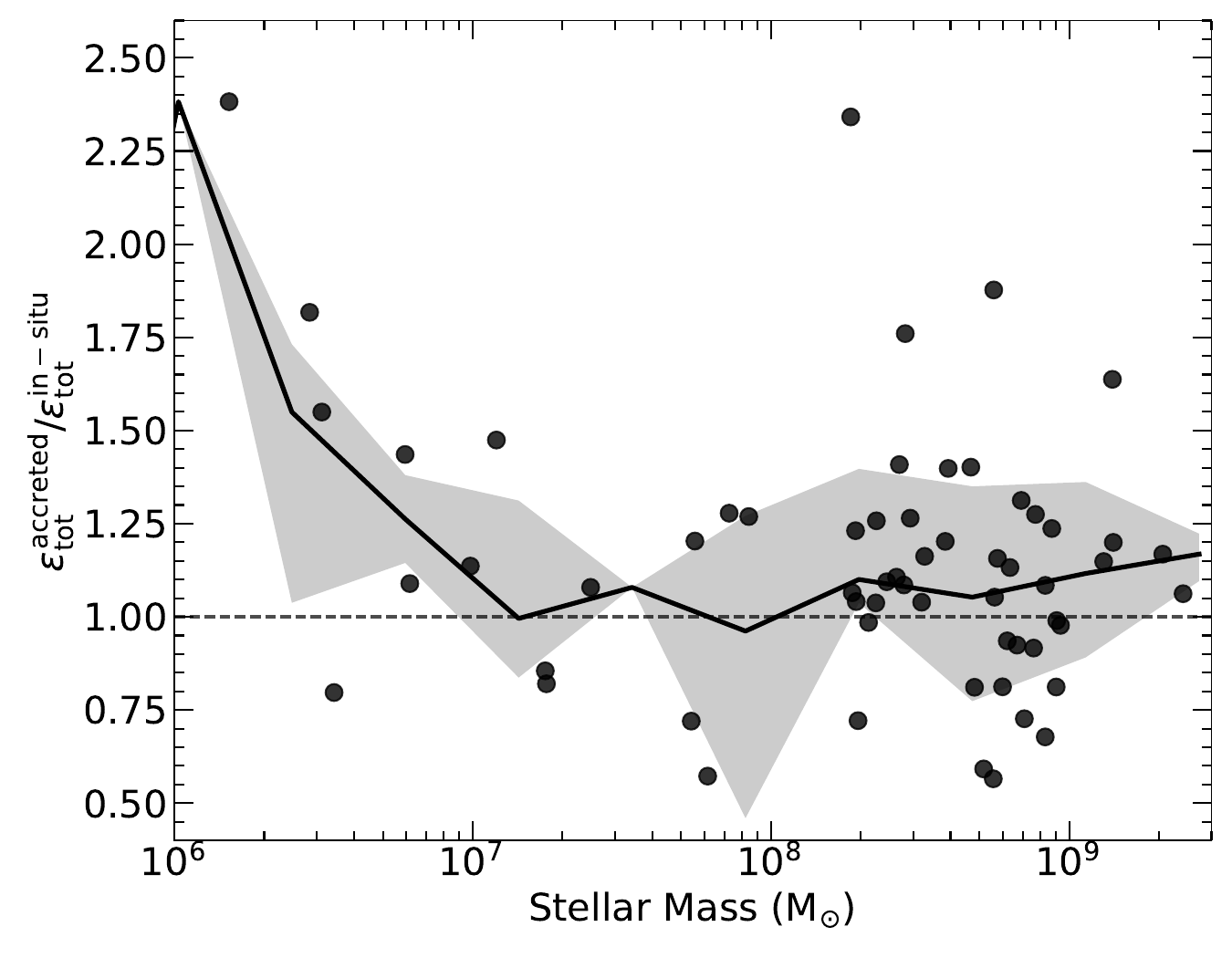}
\caption{The ratio of mass-weighted specific kinetic energy between accreted and in-situ stellar components, $\mathcal{R}_{\epsilon}$, plotted against systemic stellar mass. The solid line represent the running median, and the shaded area denotes the 68th percentile around the median value, both derived from the distribution of the black circles. The horizontal dashed-line indicates $\mathcal{R}_{\epsilon}  = 1$.}
\label{Fig:kine}
\end{figure}

We now test whether the accreted component  is kinematically distinct from the in-situ one. To compare the overall dynamical energy of the two components independently of their relative mass fractions or particle counts, we compute the mass-weighted specific kinetic energy, $\epsilon_{\mathrm{tot}}$, for each the accreted and in-situ components within each galaxy:
\begin{equation}
\epsilon_{\mathrm{tot}}^{\mathrm{com}} = \frac{\frac{1}{2} \sum_{k \in com} m_k ||\mathbf{v}_k||^2}{\sum_{k \in com} m_k},
\end{equation}
where $m_k$ is the mass of star particle $k$ and $\mathbf{v}_k$ is the particle's velocity vector in the galaxy rest frame of the centre of the mass. Using the mass-weighted specific kinetic energy, the bias from the lower number of accreted particles relative to the in-situ component can be avoided.

We then compute the mass-weighted specific kinetic energy ratio between the accreted and in-situ components for each galaxy:
\begin{equation}
\mathcal{R}_{\epsilon} \equiv \frac{\epsilon_{\mathrm{tot}}^{\mathrm{accreted}}}{\epsilon_{\mathrm{tot}}^{\mathrm{in-situ}}}.
\end{equation}
This quantity, as a function of stellar mass, is plotted in Figure~\ref{Fig:kine} with black circles. Its running median as a function of total stellar mass is shown with a solid line, while the shaded region denotes the 16th--84th percentile range around the median. The horizontal dashed-line indicates $\mathcal{R}_{e} = 1$, corresponding to equal specific kinetic energy between the accreted and in-situ stellar components.

Galaxies with $\rm{M_{\star} \lesssim 10^7\,M_{\odot}}$ have specific kinetic energy ratios $\mathcal{R}_{\epsilon} > 1$; $\epsilon_{\mathrm{tot}}$ is larger for the accreted component than for the in-situ one. This means that, in this mass range, the accreted component is kinematically hotter than stars formed in-situ. Among more massive galaxies ($\rm{M_{\star} \gtrsim 10^7\,M_{\odot}}$), those with $\mathcal{R}_{\epsilon}$ close to or below 1, the in-situ component dominates the particle number and stellar mass, and the accreted systems have likely been dissolved into a pressure-supported distribution similar to that of the in-situ stars. Those massive galaxies with high $\mathcal{R}_{\epsilon}$ have experienced later and/or major accretion events, and, the kinematical imprint of the accreted (late or major) system is still visible, leading to the high $\mathcal{R}_{\epsilon}$.

\section{Metallicities and elemental abundances}\label{Sec:metalabu}

Our simulation includes the latest nucleosynthesis yields \citep{Kobayashi20} of all major enrichment sources: core-collapse supernovae, Type Ia supernovae, and asymptotic giant branch stars, and thus our predicted metallicities and elemental abundances are comparable to observations with medium and high resolution spectroscopy.

\subsection{Accreted stars being metal-poor}
\label{Sec:metal}
\begin{figure}
\includegraphics[width=0.5\textwidth]{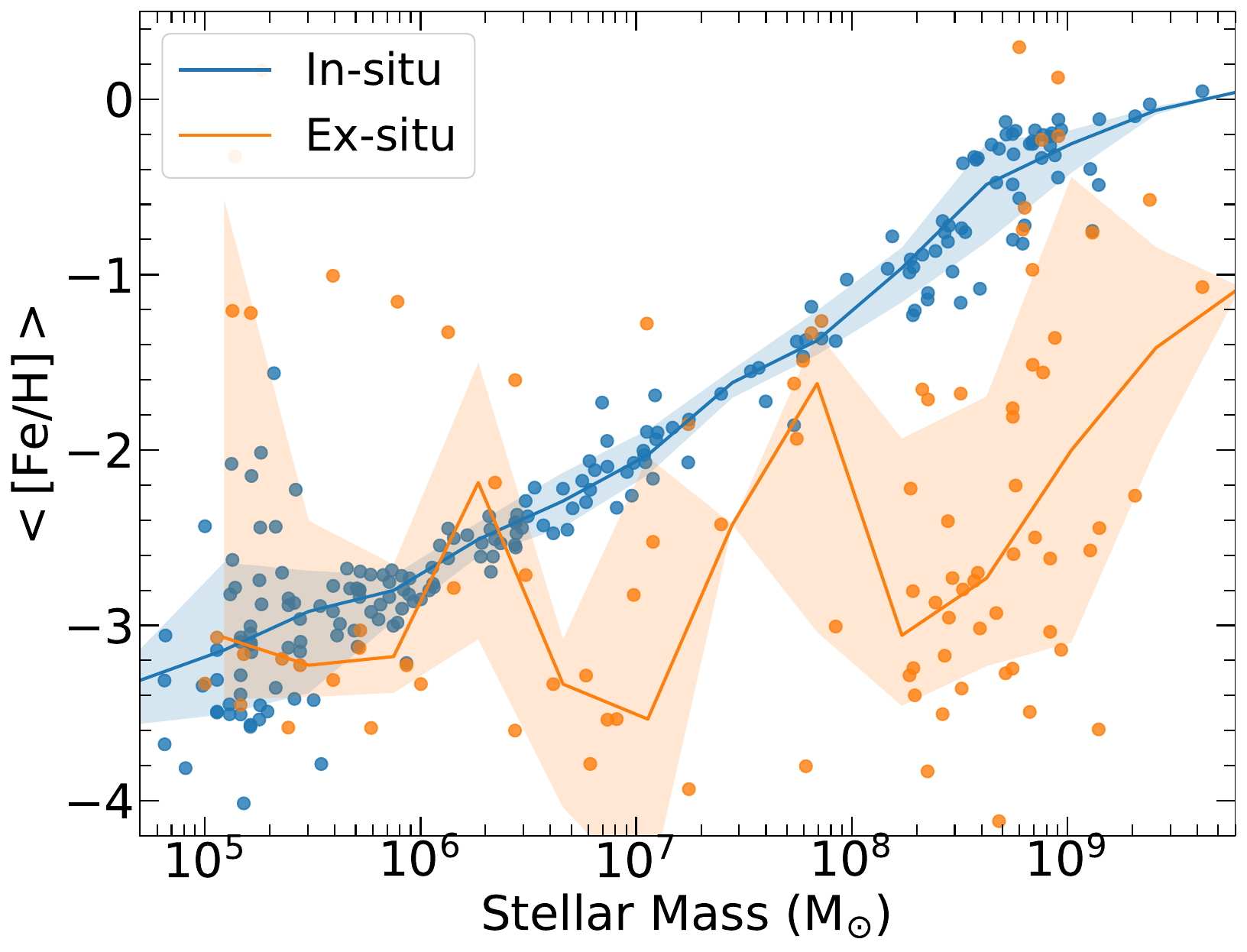}\\
\includegraphics[width=0.5\textwidth]{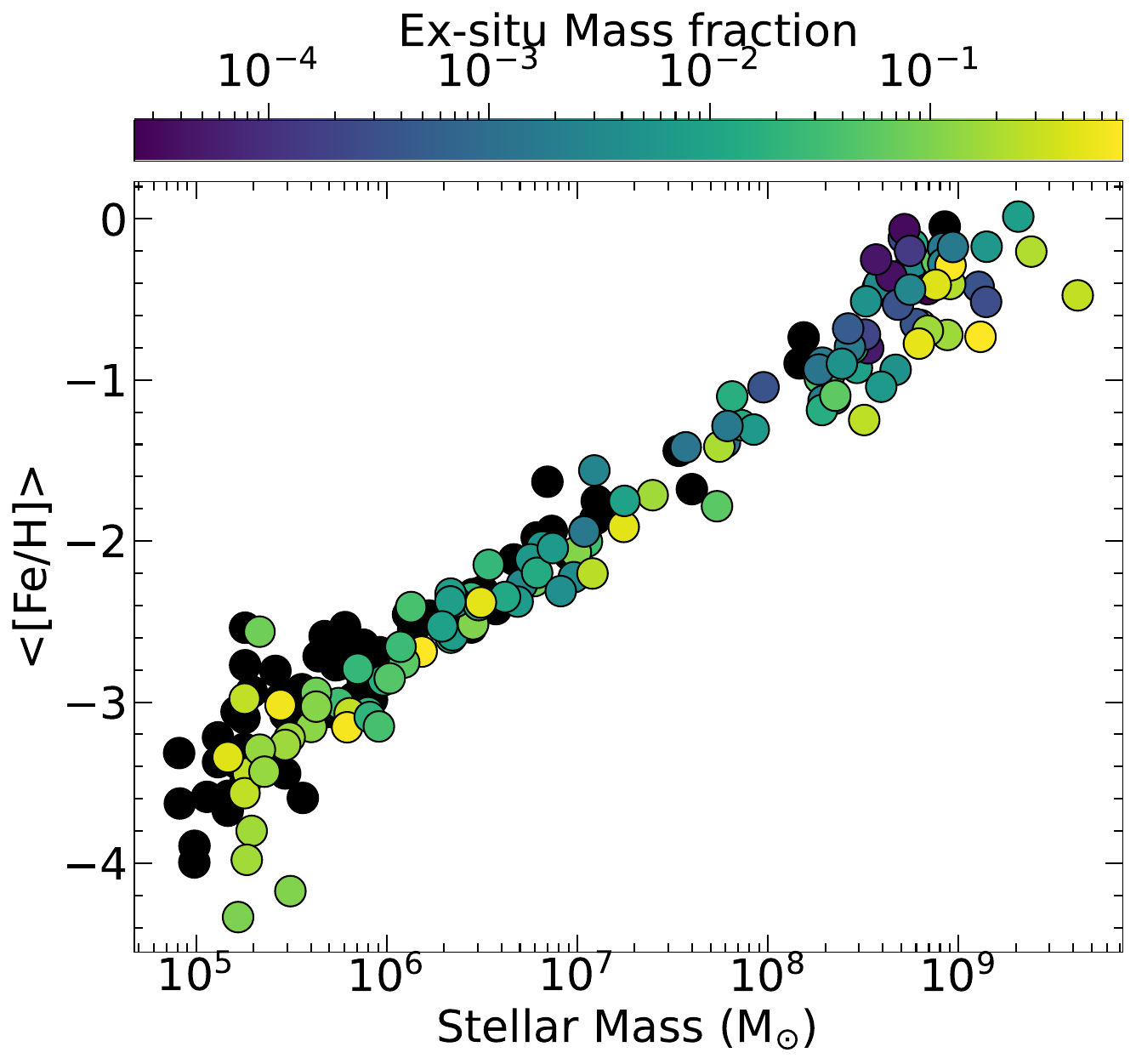}
\caption{Mean metallicity versus systemic stellar mass. \textbf{Top panel:} In-situ and ex-situ components are marked by blue and orange circles, respectively. The  lines represent the running mean metallicity, and the shaded areas denote the 68th percentile around the median values. \textbf{Bottom panel:}  Systemic mean metallicities are colour-coded by the ex-situ mass fraction.}
\label{Fig:metmass}
\end{figure}

We now test whether the accreted, ex-situ component has metallicities that differ from those of the in-situ counterpart. For each galaxy, we measure the mean \FeH{} of the in-situ and accreted stars. These values, as a function of systemic stellar mass, are shown in the top panel of Figure~\ref{Fig:metmass}. In-situ and ex-situ components are denoted by blue and orange colours, respectively, and each circle marker represents a galaxy. The top panel of Figure~\ref{Fig:metmass} also shows the running median values (solid lines) and  the 68th percentile (shaded areas) of the mean metallicities.
There is a clear and tight mass--metallicity relation among the in-situ component, with more massive galaxies having higher mean metallicities. In contrast, the accreted component shows no clear trend but a large dispersion. At $M_\star\gtrsim10^6M_\odot$, accreted components are systematically more metal-poor than their in-situ counterparts, with a few exceptions. At the low-mass end, galaxies are typically more pristine, with little or no contribution from metal-rich stars in either the in-situ or ex-situ components.

Our results are in line with previous works. For example, \citet{Celiz25}, using the TNG50 simulations, found that accreted stars are systematically more metal-poor than the in-situ component. Similarly, \citet{Starkenburg17a}, using the APOSTLE simulations \citep[e.g.][]{Fattahi16,Sawala16}, showed that the most metal-poor stars are usually located in the outskirts of simulated galaxies and trace hierarchical accretion.

The bottom panel of Figure~\ref{Fig:metmass} shows the systemic mean metallicity as a function of systemic stellar mass, with markers colour-coded by the ex-situ mass fraction. The mass--metallicity relation is tight and monotonically increasing with stellar mass, as  observed in the Local Group galaxies \citep[e.g.][]{Kirby13}. In addition, we note that at a given mass, galaxies with higher ex-situ mass fractions tend to have lower metallicities than those with smaller ex-situ fractions. As explained above, the ex-situ component is systematically more metal-poor, which lowers the mean metallicity of the systems.
Therefore, we conclude that the small scatter of the mass--metallicity relation is caused by the variation in the accretion histories.

\subsection{Accreted stars have larger elemental abundance dispersions}\label{Sec:chems}
\begin{figure}
\includegraphics[width=0.5\textwidth]{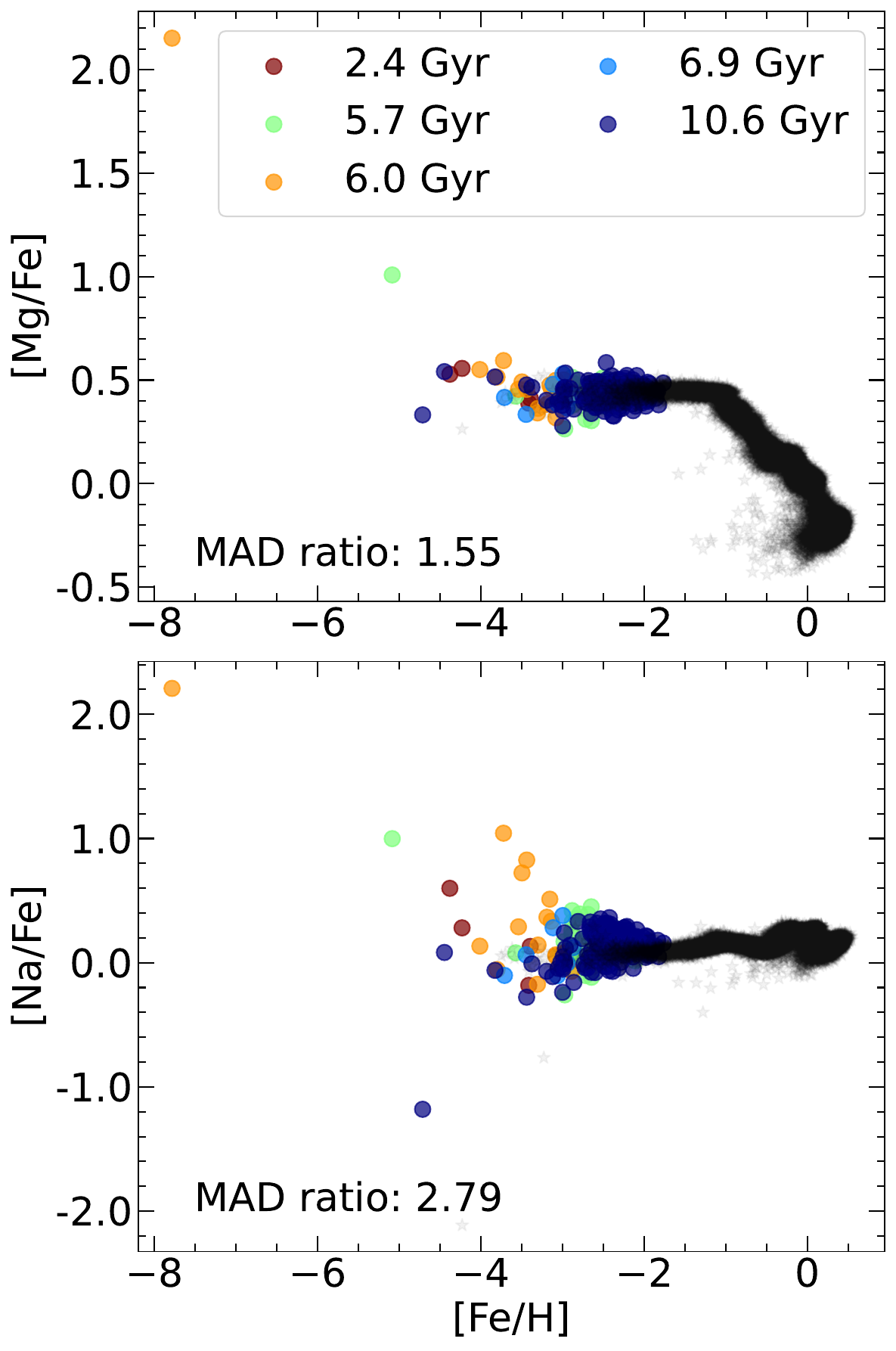}
\caption{Example of elemental abundances for the Aq-C-4-sub105 galaxy. \textbf{Top panel:} [Mg/Fe] versus [Fe/H]. \textbf{Bottom panel:} [Na/Fe] versus [Fe/H]. Black star markers denote in-situ stars, while coloured circles mark accreted stars, with each colour corresponding to an accreted system, as in Figure~\ref{Fig:infall}. The cosmic time at which systems accreted into the main progenitor is shown in the legend. MAD ratios are calculated as the median absolute deviation of the [X/Fe] distributions in the ex-situ over the in-situ low-metallicity stars ([Fe/H]~$<-1.5$).}
\label{Fig:abu}
\end{figure}

\begin{figure*}
\includegraphics[width=1\textwidth]{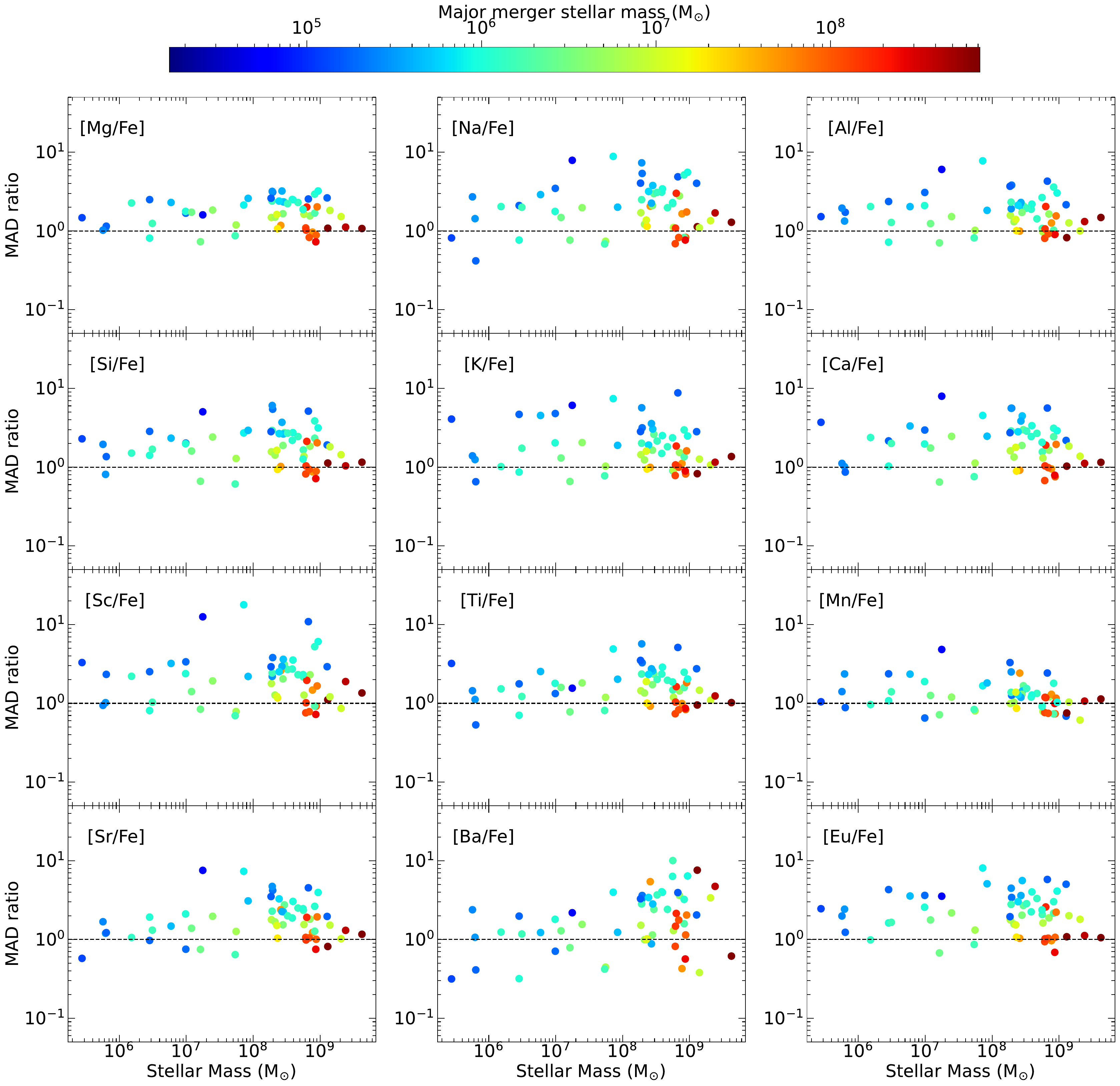}
\caption{Median absolute deviation (MAD) ratios between ex-situ and in-situ components as a function of stellar mass. Markers are colour-coded by the mass of the most massive accreted system for each galaxy. 
MAD ratios are calculated as the MAD of the [X/Fe] distributions in the ex-situ over the in-situ low-metallicity stars ([Fe/H]~$<-1.5$). Systems in these panels have at least 5 accreted star particles.}
\label{Fig:mad}
\end{figure*}

In this section, we discuss whether ex-situ stars exhibit chemical imprints that differ from those of stars formed in-situ. The two panels of Figure~\ref{Fig:abu} display the elemental abundance ratios [X/Fe] of magnesium (top) and sodium (bottom) as a function of stellar metallicity [Fe/H] for stars in the Aq-C-4-sub105 galaxy. The [X/Fe] ratios of in-situ stars (black star markers) at [Fe/H]~$\lesssim -1.0$ clearly show  homogeneous chemical evolution with mainly enrichment from core-collapse supernovae, i.e. almost constant [X/Fe] ratios. In-situ stars at higher metallicity ([Fe/H]~$\gtrsim -1.0$) are enriched by Type~Ia supernovae (SNe~Ia), i.e. showing a decreasing  [Mg/Fe] ratios toward higher metallicities. 

Ex-situ stars, instead, are more metal-poor (as discussed in \S~\ref{Sec:metal}) and show a wider range of [X/Fe] ratios than the in-situ component, including an incredibly low metallicity star at [Fe/H] $=-8$. The systems accreted at a different time are denoted with
different colours. We find that even within the same accreted system, the ex-situ stars have  show large dispersions in the elemental abundances, probably due to more inhomogeneous enrichment in the less-massive systems.

To quantify these abundance dispersions, we derive the median absolute deviations (MADs) of [Mg/Fe] and [Na/Fe] for the ex-situ and in-situ components, selecting stars with $\FeH<-1.5$. The ratios of the MAD values (ex-situ over in-situ) are reported in the top panels of Figure~\ref{Fig:abu}, and are  1.57 and 2.77 for [Mg/Fe] and [Na/Fe], respectively. The MAD ratios grater than 1 means that the overall accreted component has a much larger elemental-abundance dispersion than the in-situ counterpart.

While the previous figure shows only one example system, we now derive the MAD ratios of all galaxies  (that have at least 5 accreted star particles) in our simulation to investigate its dependence on the systemic stellar mass and their accretion history. 
The panels of Figure~\ref{Fig:mad} represent the MAD ratios for 12 elemental abundances. These elements are selected to include $\alpha$ (Mg, Si, Ca), odd-$Z$ (Na, Al, K), around Fe-peak (Sc, Ti, Mn), and neutron-capture (Sr, Ba, Eu) elements. Each circle shows the MAD ratio of a given simulated galaxy.  
The horizontal dashed-line denotes a MAD ratio equal to 1. MAD-ratio values $>1$ ($<1$) indicate that, in a given galaxy, the accreted component has larger (smaller) elemental-abundance dispersions than stars formed in-situ.

The vast majority of systems have the MAD ratios $>1$ for all [X/Fe], implying that the accreted component typically displays larger elemental-abundance dispersions.
This can be explained by a combination of two effects: (1) the chemical evolution in relatively massive systems is usually homogeneous, (as shown \citetalias{Sestito26b}) producing small dispersions in [X/Fe]; and (2) 
the [X/Fe] in the ex-situ components have underwent more inhomogeneous enrichment, implying that 
accreted systems have stellar masses much smaller than the in-situ component.

Markers are colour-coded by the stellar mass of the most massive accreted system per considered galaxy, which shows a clear trend.
While there is no strong dependence of the MAD ratios on galaxy stellar mass at present, we observe an increasing scatter in this quantity towards higher stellar masses, depending on their accretion history.
In particular, at fixed stellar mass, galaxies with higher MAD ratios are those that experienced minor merger events only.
Massive galaxies with relatively low MAD ratios (around 1 or above) have experienced the accretion of at least one relatively massive galaxy; in some of the case, the major merger re-started the in-situ star formation (see Figure~\ref{Fig:time}).

The 12 panels in Figure~\ref{Fig:mad} show that the MAD-ratio range and scatter differ among the elements considered. Mg and Ti display the smallest scatter in MAD ratios. By contrast, Ba is the element for which several galaxies show a large scatter, including MAD ratios below 1. In \citetalias{Sestito26b}, we discussed that Ba is produced by a combination of r- and s-processes operating on different timescales, leading to a large MAD even within the same galaxy. 

We also find large scatter in MAD ratios for odd-Z elements (Na, Al, K, and Sc). These scatters likely reflect the metallicity-dependent yields of these elements \citep[e.g.][]{Kobayashi06} and imply that accreted stars form in more pristine building blocks.
This is consistent with what we showed in \S~\ref{Sec:metal}.

\section{Applications of our results: Ursa Minor and Sextans}\label{Sec:example}
In this section, we apply our findings on the differences between accreted and in-situ stars to interpret the chemo-dynamical properties of stars in the Ursa Minor and Sextans dwarf galaxies. These Local Group galaxies are chosen because they are observed by PFS \citep{PFSGA} and will be targets of WEAVE \citep{WEAVE24} and 4MOST \citep[Sextans only,][]{4MOST_dwarf}.

\begin{figure}
\includegraphics[width=0.5\textwidth]{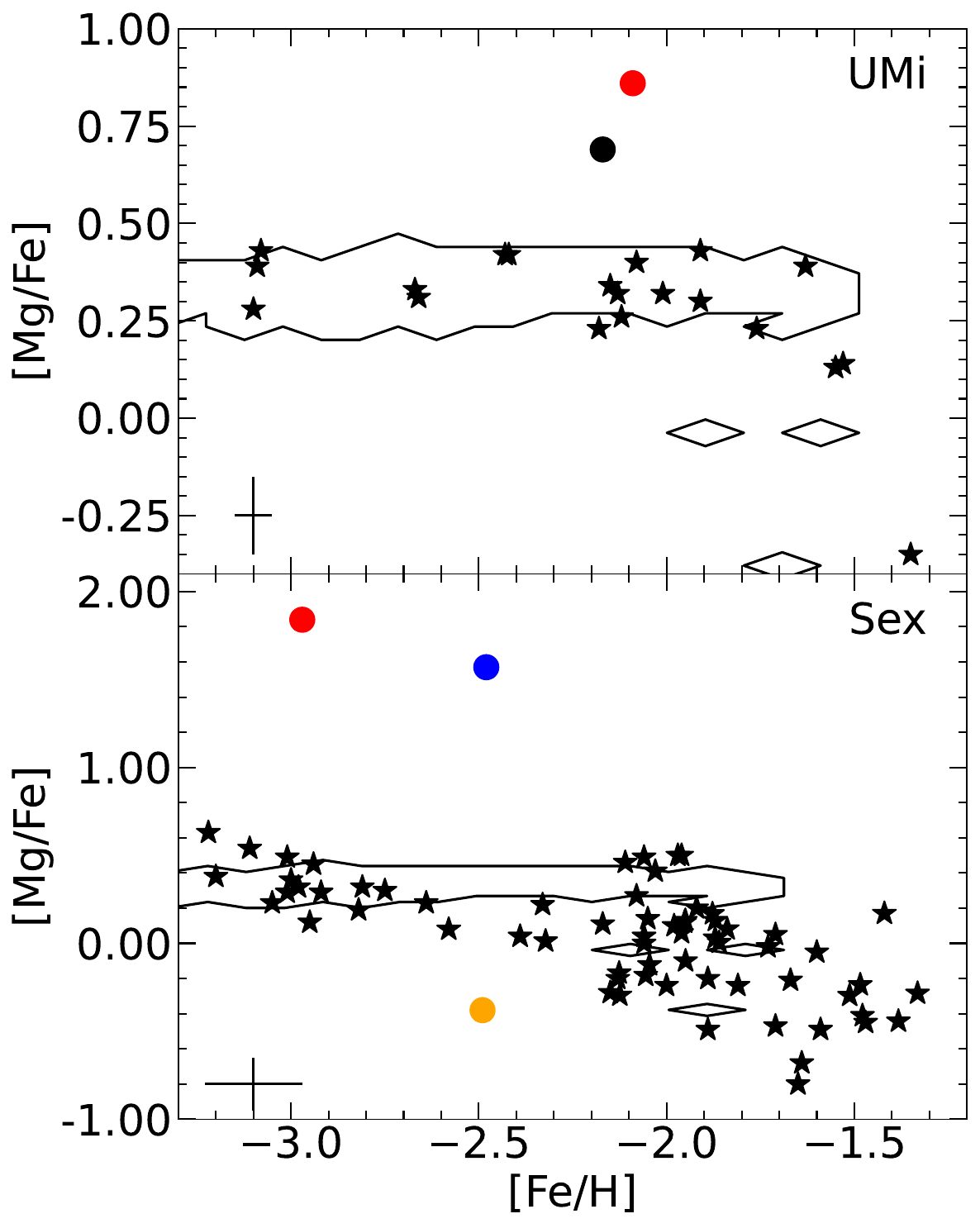}
\caption{[Mg/Fe] vs \FeH{} in the Ursa Minor and Sextans dwarf galaxies. Black contours denote the most likely area in which in-situ stars should be located, according to our simulations (Aq-C-4-sub105). 
Data points are from high-resolution spectroscopic follow-ups. Black star markers denote the candidate in-situ stars. Coloured circles mark candidate accreted stars discussed in the text. 
\textbf{Top panel:} Ursa Minor stars are from \citet{Shetrone01}, \citet{Sadakane04}, \citet{Cohen10}, \citet{Kirby12}, \citet{Ural15}, and \citet{Sestito23Umi}. \textbf{Bottom panel:} Sextans stars are from \citet{Mashonkina17b}, \citet{Lucchesi20}, \citet{Theler20}, and \citet{Roederer23}.}
\label{Fig:umisex}
\end{figure}

We use metal-poor stars observed with high-resolution spectroscopic follow-up in Ursa Minor \citep{Shetrone01,Sadakane04,Cohen10,Kirby12,Ural15,Sestito23Umi} and in Sextans \citep{Mashonkina17b,Lucchesi20,Theler20,Roederer23}.
The two panels of Figure~\ref{Fig:umisex} show [Mg/Fe] versus [Fe/H] for Ursa Minor (UMi, top panel) and Sextans (Sex, bottom panel).
We compare them to the in-situ component of Aq-C-4-sub105 (black contours), which can defines the most likely region in this chemical space  to find in-situ stars. Note that, its mean [Mg/Fe] is adjusted to match the observed level of [Mg/Fe] in the two galaxies.

The UMi stars with $\FeH\gtrsim-2.0$ show the imprints of SNe~Ia, as discussed in \citet{Sestito23Umi}. At low metallicities ($\FeH\lesssim-2.0$), the [X/Fe] values become almost constant, with the exception of two Mg-rich stars. Similarly in Sextans, SNe~Ia contribute at $-2.0<\FeH<-1.5$ \citep{Theler20,Sestito26}. Therefore, we focus the discussion on stars with $\FeH<-2.0$ in both systems to avoid contributions from SNe~Ia. Stars that are located far from the black contours are accreted-star candidates, which are discussed in detail below.

In UMi (top panel), there are two stars, outside the contour, strongly enriched in Mg (circles). The second most Mg-rich star  (black circle) was analysed and classified as a carbon star in \citet[][the K star]{Shetrone01}, i.e. its chemical abundances are heavily affected by binary exchange, and thus we cannot confirm its accreted nature.
The other star with the highest [Mg/Fe] (red circle) was analysed in \citet[][Target~1]{Sestito23Umi}. The high enhancement in Mg also makes this star an outlier in the [Ca, Na/Mg] ratios compared to other UMi members \citep{Sestito23Umi}. The star is Ba-poor, and is located in the extreme outskirts of UMi, at $\sim11.7 r_{\rm h}$. 
\citet{Sestito23Umi} discussed the possibility that the origin of this Mg-rich star could be linked to inhomogeneous enrichment. Another peculiarity of UMi's outskirts is that its stellar surface number density significantly exceeds an exponential profile at distances $\gtrsim3 r_{\rm h}$ \citep{Sestito23Umi,Jensen24}, which might be due to stellar feedback, or tidal perturbations from the Milky Way  \citep{Sestito23Umi}. On the other hand, \citet{Boyea26} proposed that the stellar surface number distribution of UMi should not be perturbed by Galactic tides.

A major accretion event in UMi was proposed by \citet{Pace20} from the presence of two components; the metal-poor component is kinematically hotter than the metal-rich one. \citet{Sestito23Umi} discussed how velocities and metallicities alone are insufficient to distinguish a merging event from outside-in star formation \citep[e.g.][]{Hidalgo13,BenitezLlambay16}.
Comparing to our simulations, we can conclude that this star is likely accreted and that the peculiar abundance pattern is due to inhomogeneous enrichment in a small building block of UMi.

Sextans (bottom panel) has three stars outside the contour (coloured circles),  two extremely Mg-enriched and one Mg-poor.
The star with the highest [Mg/Fe] (red circle) was observed and analysed by \citet[J100801.54$+$000108.1]{Roederer23} as the outermost target in their sample, located at $\sim10.7r_h$. The star shows a peculiar chemical pattern with enhancement in Na, Mg, Si, and K, but depletion in neutron-capture elements (Sr, Ba, and Eu). It is carbon-enhanced and classified as CEMP-no \citep{Beers05}, i.e. a chemical pattern caused by primordial core-collapse supernova \citep[e.g.][]{Norris13}, and not related to binarity as the star in UMi. Given its peculiar chemical enrichment w.r.t. other Sex members and its extreme outskirts location, this star could be the relics of an accretion event.
The star with the second-highest [Mg/Fe] (blue circle) and the Mg-poor star (orange circle) are analysed in \citet{Theler20}, however their spectra have low signal-to-noise ratio and the authors derived limited measurements of elemental abundances. We refrain to conclude on their nature, and these stars remain as accreted candidates.

The metallicity distribution of Sex was suggested to be compatible with the accretion of various small building blocks \citep[e.g.][]{Cicuendez18,Deason23,Roederer23,Tolstoy25}.
From our analysis we can conclude that the system might have experienced the accretion of small building blocks that deposited stars in its outskirts.
Our simulations was also used in \citet{Sestito26} to interpret the metallicity and velocity profiles of Sex stars observed by DESI DR1 \citep{DESIstellarcat}. The simulated dwarf that best matched the velocity and metallicity of Sex experienced no major merger event.
This is not in contrast with previous findings because the building blocks of Sextans should have been similar in mass to ultra-faint dwarfs \citep{Cicuendez18,Deason23,Roederer23} and, therefore, below the mass scale that we can resolve with our simulations ($<10^4\rm{M_{\odot}}$).

\section{Summary}\label{Sec:summary}
Using our high-resolution chemo-dynamical cosmological zoom-in simulations of a Milky Way--type galaxy, we investigated the hierarchical accretion of its satellite galaxies, spanning $\sim5$ orders of magnitude in stellar mass. We used particle infall time and birth time to identify accreted (ex-situ) and in-situ stars in each galaxy (see Figures~\ref{Fig:example} and \ref{Fig:infall}). We find that:

\begin{enumerate}
    \item The number of accreted systems is generally higher in more massive galaxies, and the ex-situ mass fraction spans from a few $10^{-5}$ up to $\sim0.6$ of the total stellar mass (Figure~\ref{Fig:number_ratio}). Some galaxies have no resolved accreted building blocks in our analysis ($\gtrsim10^4\,\rm{M_{\odot}}$).
    \item Our simulated galaxies show a wide diversity of star-formation histories and hierarchical accretion events. Some galaxies display a chaotic early assembly phase, whereas others experience only a few accretion events (Figure~\ref{Fig:growth}).
    \item The epoch of the last accretion event does not depend strongly on total stellar mass. For about two-thirds of the systems, accretion is completed within $\sim3$~Gyr after the Big Bang (Figure~\ref{Fig:time}). The least massive galaxies end their star formation early, whereas more massive galaxies can re-start star formation after (wet) mergers (Figures~\ref{Fig:growth} and \ref{Fig:time}).
    \item The fraction of accreted stars increases with radius in each galaxy. In particular, the extreme outskirts of galaxies with $\rm{M_{\star}\lesssim10^7\,M_{\odot}}$ are dominated by accreted stars (Figure~\ref{Fig:distance}), while the inner regions are populated mostly by in-situ stars.
    \item Accreted stars are kinematically hotter than the in-situ component, especially in galaxies with $\rm{M_{\star}\lesssim10^7\,M_{\odot}}$. In more massive galaxies, the kinetic energy of ex-situ and in-situ components can be similar.
\end{enumerate}

Our simulation follows inhomogeneous enrichment of all stable elements using the nucleosynthesis yields of \citet{Kobayashi20}, enabling a direct comparison of chemical properties with observations. We find that:

\begin{enumerate}[resume]
    \item The accreted component is more metal-poor than the in-situ component at $\rm{M_{\star}\gtrsim10^6\,M_{\odot}}$. In less massive systems, both the in-situ and ex-situ components are typically dominated by low-metallicity stars (top panel of Figure~\ref{Fig:metmass}).
    \item The global metallicity--mass relation is tight (\citetalias{Sestito26b}), with the remaining scatter driven by variations in accretion history: at fixed stellar mass, galaxies with a higher accreted fraction have a lower mean metallicity (bottom panel of Figure~\ref{Fig:metmass}).
    \item For most galaxies, the elemental-abundance dispersion is higher in the ex-situ component, likely due to the inhomogeneous enrichment in the small accreted systems (Figures~\ref{Fig:abu}~and~\ref{Fig:mad}).  
    More massive galaxies that experienced a major merger  have lower MAD ratios (still $\gtrsim1$) than those with minor mergers only.
    \item The MAD-ratio distribution also depends on the element: Mg and Ti show relatively narrow distributions, whereas Sc and Ba are broader. For Ba, several galaxies have MAD ratios below 1, which we attribute to the combination of s- and r-process production channels. Odd-$Z$ elements also exhibit large scatter in MAD-ratio values, likely reflecting metallicity-dependent yields and the fact that accreted stars formed in more metal-poor building blocks (Figure~\ref{Fig:mad}).
    \item Applying our simulation prediction to observed elemental abundances, we show that UMi and Sex underwent hierarchical accretion of small building blocks (Figure~\ref{Fig:umisex}), based on the presence of an extended stellar halo whose chemical patterns indicate inhomogeneous enrichment.
\end{enumerate}

As we show in this paper,  elemental abundances help constrain the merging histories of satellite galaxies.
Stars with [X/Fe] values far from a system's median likely trace inhomogeneous enrichment, a typical feature of low-mass building blocks. 
Our simulation can provide [X/Fe] regions criteria to identify accreted components in dwarf galaxies and to distinguish their chemo-dynamical properties from those of their in-situ counterparts, and can be used for interpreting upcoming Galactic archaeology MOS surveys, namely PFS \citep{PFSGA}, 4MOST \citep{4MOST_hrdisk,4MOST_dwarf}, DESI \citep[][]{DESI16}, WEAVE \citep{WEAVE24}, and future higher-resolution spectrographs (e.g. WST; \citealt{WST}).

\section*{Acknowledgements}
FS wishes to thank Julio Navarro for the insightful chat.
FS and CK acknowledge funding from the UK Science and Technology Facilities Council through grant ST/Y001443/1. 
This work has made use of the University of Hertfordshire's high-performance computing facility \url{http://uhhpc.herts.ac.uk/}.
This work used the DiRAC Memory Intensive service (Cosma8 / Cosma7 / Cosma6 [*]) at Durham University, managed by the Institute for Computational Cosmology on behalf of the STFC DiRAC HPC Facility (www.dirac.ac.uk). The DiRAC service at Durham was funded by BEIS, UKRI and STFC capital funding, Durham University and STFC operations grants. DiRAC is part of the UKRI Digital Research Infrastructure.

\section*{Data Availability}
Data extracted from the simulations can be shared upon reasonable request.

\bibliographystyle{mn2e}
\bibliography{hierarchical}

\label{lastpage}

\bsp	

\end{document}